\documentclass[journal]{IEEEtran}
\usepackage{amsmath,amsfonts}
\usepackage{algorithmic}
\usepackage{algorithm}
\usepackage{array}
\usepackage[caption=false,font=normalsize,labelfont=sf,textfont=sf]{subfig}
\usepackage{textcomp}
\usepackage{stfloats}
\usepackage{url}
\usepackage{verbatim}
\usepackage{graphicx}
\usepackage{cite}
\usepackage[acronym]{glossaries}

\newacronym{sota}{SoTA}{State of The Art}

\newacronym{ghg}{GHG}{Green House Gases}

\newacronym{mae}{MAE}{Mean Absolute Error}
\newacronym{mse}{MSE}{Mean Squared Error}
\newacronym{rmse}{RMSE}{Root Mean Square Error}

\newacronym{mpc}{MPC}{Model Predictive Control}

\newacronym{ml}{ML}{Machine Learning}
\newacronym{nn}{NN}{Neural Network}

\newacronym{rl}{RL}{Reinforcement Learning}
\newacronym{iql}{IQL}{Implicit Q-Learning}

\newacronym{jepa}{JEPA}{Joint Embedded Predictive Architecture}
\newacronym{sigreg}{SIGReg}{Sketched Isotropic Gaussian Regularization}
\newacronym{ssigreg}{SSIGReg}{Subspace Sketched Isotropic Gaussian Regularization}

\newacronym{wmodel}{WM}{World Model}

\newacronym{mlp}{MLP}{Multi-layer Perceptron}
\newacronym{lstm}{LSTM}{Long Short-Term Memory}

\newacronym{ict}{ICT}{Information and Communications Technology}

\newacronym{qos}{QoS}{Quality-of-Service}
\newacronym{qoe}{QoE}{Quality-of-Experience}

\newacronym{cdn}{CDN}{Content Delivery Network}

\newacronym{ott}{OTT}{Over-the-Top}
\newacronym{vod}{VoD}{Video-on-Demand}

\newacronym{has}{HAS}{HTTP Adaptive Streaming}
\newacronym{dash}{DASH}{Dynamic Adaptive Streaming over HTTP}
\newacronym{hls}{HLS}{HTTP Live Streaming}
\newacronym{cmaf}{CMAF}{Common Media Application Format}

\newacronym{abr}{ABR}{Adaptive Bitrate}
\newacronym{vbr}{VBR}{Variable Bitrate}

\newacronym{siti}{SiTi}{Spatial and Temporal}
\newacronym{jnd}{JND}{Just-Noticeable Difference}

\newacronym{vmaf}{VMAF}{Video Multi-Method Assessment Fusion}

\usepackage{orcidlink}
\hypersetup{hidelinks}

\usepackage{xcolor}

\usepackage{makecell}
\usepackage{bm}
\usepackage{booktabs}

\newif\ifanon
\anonfalse   

\begin{document}

\title{ABR-JEPA: Energy-Aware ABR Algorithm using JEPA World Models}

\ifanon
    \author{Anonymous Author(s)}
\else
\author{Finn~Dudley\orcidlink{0009-0009-1948-2111}, 
        Iain~Rice\orcidlink{0000-0003-4814-8920},
        Yonghao~Wang\orcidlink{0000-0002-4924-2508},
        and~Waqas~ur~Rahman\orcidlink{0000-0002-3849-6596}
\thanks{Manuscript received Month DD, YYYY; revised Month DD, YYYY.}%
\thanks{The authors are with Birmingham City University, Birmingham, United Kingdom
(e-mail: finn.dudley@mail.bcu.ac.uk; iain.rice@bcu.ac.uk;
yonghao.wang@bcu.ac.uk; waqas.rahman@bcu.ac.uk).}%
\thanks{Corresponding author: Finn Dudley.}}

\markboth{IEEE Transactions on ----,~Vol.~XX, No.~X, Month~YYYY}
{Dudley \MakeLowercase{\textit{et al.}}: ABR-JEPA: Energy-Aware ABR Algorithm using JEPA World Models}
\fi


\maketitle
\IEEEpeerreviewmaketitle

\begin{abstract}
Energy-aware \acrfull{abr} algorithms aim to reduce energy consumption while maintaining a high level of \acrfull{qoe}. However, achieving both objectives simultaneously remains a challenge as reducing energy consumption can negatively affect video quality.
This work introduces ABR-JEPA, which integrates a \acrfull{jepa} world model directly into representation selection, with the aim of maximising the perceptual quality obtained per unit of energy. Its latent space is geometrically shaped that distance represents the \acrshort{qoe}-energy cost of a representations state transition, enabling selection through \acrfull{mpc} over latent predictions rather than a learned policy.
The formulation is evaluated on unseen content, and network traces against both \acrshort{qoe}-focused and energy-aware (E-WISH) algorithms, improving \acrshort{qoe} by 14.05-74.54\% over \acrshort{qoe} focused algorithms while consuming on average 2.1\% less end-to-end energy. 
Against E-WISH, it improves \acrshort{qoe} and \acrfull{vmaf} by 15.74\% and 22.78\%, respectively, for a 2.38\% increase in energy but yielding a 12.19\% higher \acrshort{qoe} per kilowatt.
These results demonstrate that latent-space planning can balance \acrshort{qoe} and energy efficiently, committing additional energy when it yields substantial gains in perceptual quality.
\end{abstract}


\section{Introduction} \label{sec:introduction}

Video streaming represents an increasingly dominant proportion of global traffic, with video content accounting for 75\% of mobile network traffic at the end of 2025 \cite{ericsson_ericsson_2026}, while previous estimates suggesting it may account for up to 80\% of overall internet traffic \cite{interdigital_spotlight_2025}.
In conjunction with this growth, the sustainability associated with video delivery has become an increasing concern, with \acrfull{ott} television and video services estimated to account for 4\% of global $CO_2$ emissions \cite{interdigital_spotlight_2025}.
Consequently, managing this rising cost while maintaining an acceptable \acrfull{qoe} is an increasingly relevant optimisation objective. 
\acrfull{has} has become the primary technique for \acrshort{ott} video delivery, primarily \acrfull{dash} \cite{moving_picture_experts_group_mpeg-dash_2022}. Utilizing HTTP allows for wide client-side compatibility, from web browsers to mobile applications. \acrshort{dash} uniformly segments video content into multiple chunks of fixed duration (i.e., 1, 2, or 4 seconds). Each chunk is encoded in multiple discrete bitrates and resolutions (defined as a bitrate ladder), for dynamic selection and adaptation during a streaming session based on client conditions.
On the client, an \acrfull{abr} algorithm performs the bitrate selection process, drawing on recorded network throughput, playback buffer health, and previous selection decisions.
Conventionally, the primary goal being to maximise the viewers \acrshort{qoe}, balancing delivered quality against undesirable states such as rebuffering.
With the rise in global $CO_2$ emissions, this objective has been extended for included energy-awareness, through client, network, or end-to-end energy usage.
At scale, however, in \acrfull{vod} contexts client devices are estimated to dominate total consumption~\cite{herglotz_sweet_2023}.
As the \acrshort{abr} algorithms influence the data retrieved, transmitted, decoded, and displayed, their selections influence energy usage across the entire delivery chain.
Energy-aware approaches demonstrate the potential of joint \acrshort{qoe}-energy optimisation, typically seeking to reduce energy usage while maintaining acceptable \acrshort{qoe}.

However, the balance between energy and quality forms a Pareto frontier, where gains of on objective are only obtained at cost of the other \cite{katsenou_rate-quality_2024}. This trade-off implies that as energy-aware methods approach it, further improvements in both energy usage and \acrshort{qoe} will become increasingly marginal.
As this frontier is approached, the efficiency of each selection should also inform selection, allowing an increased use of energy in periods where lower-energy representations are disproportionate in quality leading to higher \acrshort{qoe}.
Prioritising the efficiency of perceptual quality obtained against the energy expended, rather than energy reduction alone, ensures selections that are both perceptually and energetically efficient.

To this end, this work formulates \acrshort{abr} streaming as a control problem, integrating a \acrfull{jepa} world model \cite{lecun_path_2022} directly into the \acrshort{abr} algorithm, termed \acrshort{abr}-\acrshort{jepa}.
The increasing adoption of \acrshort{jepa} world models for  action-conditioned control and planning scenarios \cite{vujinovic_act-jepa_2025, maes_leworldmodel_2026} makes them well suited to this setting.
Unlike policy learning, which primarily benefits from data near desirable behaviour, a world model must learn how the environment responds to any action, including the suboptimal.
Its data therefore requires high variance capturing the consequences of a broad range of actions.
Simulation offers a practical means of obtaining such data, yet existing \acrshort{abr} simulators are designed for policy training or session-level \acrshort{qoe} evaluation, lacking the capacity for large-scale state exploration with per-decision outputs.
Specifically, this paper:
\begin{itemize}
    \item introduces Apollo\footnote{\ifanon{Anonymous Link}\else\url{https://github.com/F-Dudley/Apollo-ABR}\fi}, an extensible \acrshort{abr} simulator for permutation-driven generation of temporally ordered state, representation, and outcome trajectories, validated against the dash.js reference player.
    
    \item formulates energy-aware representation selection as model-based control, in which \acrfull{mpc} plans over the action-conditioned latent space of a \acrshort{jepa} world model through finite horizon prediction.
    To our knowledge, this direct integration into the \acrshort{abr} algorithm for representation selection has not been explored.
    
    \item defines a transition cost of \acrshort{abr} representation selection to construct a energy-aware geometric latent-space, such that latent distance represents its \acrshort{qoe}-energy aware costing.

    \item evaluates the proposed approach against both \acrshort{qoe}-oriented and energy aware \acrshort{abr} algorithms using unseen video content and network traces, examining the trade-off between perceptual quality and energy consumption.
    
\end{itemize}
Across these contributions, ABR-JEPA achieves the highest \acrshort{qoe} of all evaluated, exceeding the energy-aware E-WISH by up to 15.74\%, and improves \acrshort{qoe} per kW by up to 12.19\%.

The rest of this paper is structured as follows..
Section \ref{sec:related_work} reviews related work in \acrshort{has} and its emerging energy-aware counterpart, suitability of \acrshort{jepa} in control scenarios, and \acrshort{abr} simulation.
Section~\ref{sec:apollo} introduces Apollo, an open-source \acrshort{abr} simulator.
Section \ref{sec:methodology_abrjepa} presents the proposed ABR-JEPA methodology, comprising dataset generation in Section \ref{sec:methodology_dataset}, the \acrshort{jepa} formulation in Section \ref{sec:methodology_worldmodel}, and the \acrshort{mpc} integration in Section \ref{sec:methodology_abrjepa}.
Section \ref{sec:evaluation} evaluates the learned world model and the \acrshort{abr} algorithm integration through model-fit metrics and controller-level performance.
Finally, Section \ref{sec:conclusion} concludes the paper, and suggests future work.

\section{Related Work} \label{sec:related_work}

%
%
Traditionally, \acrshort{abr} algorithms have been defined into buffer-based, throughput-based, and hybrid with modern interpretations including \acrfull{ml}-based, and control-based \cite{yousef_abr_2020}.
Throughput algorithms select the highest bitrate available considered sustainable under the estimated throughput conditions, aiming to avoid playback stalls. \,FESTIVE \cite{jiang_improving_2012} demonstrated a throughput-oriented design while suggesting the strengths of balancing, efficiency, fairness and stability, over purely following bandwidth measurements.
In contrast, buffer-based algorithms rely upon playback buffer occupancy as the primary value for adaptation. For example, BOLA \cite{spiteri_bola_2020} applied Lyapunov optimisation to balance perceptual quality against rebuffering risk and severe bitrate oscillation, selecting more restrictively under near-empty buffer states and increased leniency once a certain safety factor is met.
Hybrid algorithms combine these perspectives by considering both buffer state and estimated throughput.
DYNAMIC \cite{spiteri_theory_2019} performs state switching between BOLA and a throughput-based ruling according to current buffer health; When low throughput is used to reduce starvation risk, while BOLA is applied once within beyond a set healthy region.
WISH \cite{nguyen_wish_2021} introduced a weighted sum model for bitrate selection, incorporating costing for: throughput, buffer-health, and quality. These terms accounted for selected representation, the risk of buffer under running, and the utility of representation quality while mitigating abrupt oscillations between neighbouring levels.
Control-based algorithms have been dominated by \acrshort{mpc} architectures, particularly RobustMPC \cite{yin_control-theoretic_2015}. RobustMPC formulates representation selection as a predictive optimal control problem, evaluating candidate trajectories over a finite planning horizon. Each candidate trajectory is scored according to expected quality, rebuffering risk, and bitrate smoothness, using a throughput estimate that is dynamically adjusted according to recent prediction error.
This allows the algorithm to account for downstream effect of current representation choices, while adjusting for current state observations. 
More recently, BayesMPC \cite{kan_uncertainty-aware_2021} extended this formulation by incorporating a Bayesian Neural Network to estimate real-time network uncertainty distributions. This allows for the controller to more explicitly evaluate the risk during future horizon selection, while reducing the computational overhead of the optimisation step.
Fugu \cite{yan_learning_2020} retains a classic \acrshort{mpc} procedure while introducing a deep \acrfull{nn} for probabilistic transmission time prediction of candidate video chunks. They limited the scope of \acrshort{ml} integration to aspects that can checked soon after, due to finding sophisticated schemes difficult to outperform simpler alternatives.
Learning-based \acrshort{abr} extended the idea of addressing adaptive streaming as a control problem while introducing neural optimisation into representation selection, with Pensieve \cite{mao_neural_2017} serving as a major catalyst.
Pensieve formulated the first \acrfull{rl}-based \acrshort{abr} algorithm, using an actor-critic architecture trained with a simulated streaming environment, that outperformed established approaches of the time. Subsequent work extending this direction for improved \acrshort{qoe} through alternative architectures in Soft Actor-Critic \cite{naresh_sac-abr_2022} and Asynchronous Advantage Actor-Critic \cite{naresh_deep_2023}, as well as optimisation for heterogeneous network conditions such as 5G \cite{arunruangsirilert_pensieve_2023}.
Yet, these approaches optimise for purely \acrshort{qoe}-centric objectives without regard to the energy consumption.
With the overall rise of energy consumption in \acrshort{ott} video services, this has motivated energy-aware adaptations of \acrshort{has}.

%
%
Recent work in Green-\acrshort{has} centres around \acrshort{abr} algorithm optimisation, and parameterisation of impactful features upon energy-consumption.
GreenABR \cite{turkkan_greenabr_2022} directly implements an \acrshort{rl} model into the \acrshort{abr} algorithm, including an predicted energy consumption within the reward function. Additionally, they opted for \acrshort{vmaf} over bitrate as the primary selection metric linking the decision process to more quality-aware decision making. Their approach showed up to 57\% savings in average energy consumption, 84\% less rebuffering, and near-zero capacity violations, providing a balance of improving \acrshort{qoe} while decreasing energy consumption. However, they were limited to a finite set of representations per-model which they resolved in GreenABR+ \cite{turkkan_greenabr_2024} by extending the initial architecture through a continuous to discrete conversion for video representation sets, allowing for wider compatibility.
E-WISH \cite{lorenzi_e-wish_2024} adapted the WISH algorithm \cite{nguyen_wish_2021} for energy-awareness, through inclusion of a derived energy metric from Herglotz et al. \cite{herglotz_modeling_2022} in the weighted sum, to provide a energy-aware heuristic adaptation scheme. Similar to BOLA, they included two modes of operation depending on the current buffer level to avoid stalling in a conservative mode, then a standard operation mode. Their proposed showed improvements of both \acrshort{qoe} and energy consumption.
Vu Huu et al. \cite{vu_huu_qoe-energy_2025} employed a Lagrange multiplier method for simultaneous energy reduction and \acrshort{qoe} improvement. Through estimated \acrshort{qoe} factoring stalling, switching, and video quality, in conjunction with a energy prediction model.
EnDASH \cite{mondal_endash_2020} combined both Random Forest Learning and \acrshort{rl} for dynamic buffer length tuning, based upon predicted cellular network throughput for improved energy consumption. They aggressively download video chunks in high throughput regions and adjusts the playback buffer according. While this showed an improved maximum energy consumption, the \acrshort{qoe} was impacted.
Alternatively, PEO \cite{qian_harmonizing_2022} exploits a brightness scaling mechanism around video content luminance and screen brightness, reducing the screen bright for improved energy usage and improving content luminance to counteract perceived brightness loss. Additionally, they include motion-awareness for monitoring vibration induced \acrshort{qoe} degradation and minimise bitrate-inefficiency.
Similarly, OLED-EQ \cite{nguyen_oled-eq_2025} investigated a similar phenomenon for OLED displays and brightness reduction for energy improvement, performing an analysis of the affected \acrshort{qoe}.

%
%
Learning-based approaches have largely followed the \acrshort{rl} paradigm, which requires a simulation environment in which the policy interacts and is trained. In \acrshort{abr}, world models have been explored for this role.
Brown et al. \cite{brown_world-models_2020} introduced a learned world-model for \acrshort{abr} streaming, using it as an environment for \acrshort{rl} policy training rather then direct simulator interaction. 
The resulting policies were shown to outperform rule-based heuristics, while also achieving lower variance and improve sample efficiency. This highlights that the design of simulation environments directly affects the downstream downstream effectiveness of leaned \acrshort{abr} approaches \cite{pereira_cross-layer_2018}.
World models provide an alternative to learning only direct state-to-action mapping by instead modelling characteristics of the environment and how it evolves under different actions.
Recent work has increasingly explored world-models for control, particularly in robotics, using \acrshort{jepa} \cite{lecun_path_2022}.
Rather then reconstructing future observations, \acrshort{jepa} learns relationships between current and future states within a shared latent space.
Initial formulations establish its predictive representation learning principle, with V-\acrshort{jepa} \cite{bardes_revisiting_2024} extending it to temporal video sequences. Subsequent approaches have adapted \acrshort{jepa} towards more direct action-conditioned control, including ACT-\acrshort{jepa} \cite{vujinovic_act-jepa_2025} and LeWorldModel \cite{maes_leworldmodel_2026}. 
These approaches demonstrate the suitability of latent predictive models for action-conditioned planning.
This paradigm aligns closely with the requirements of an \acrshort{has}, particularly within the \acrshort{abr} algorithm.
As representation selection must account for fluctuating client conditions, drawing on recent network and playback history, while anticipating future consequences of choices.
A \acrshort{jepa} world model captures both aspects directly, through its encoded temporal context for historical data and future state prediction under a candidate action.
Direct integration of a \acrshort{jepa} world model into the \acrshort{abr} controller therefore offers a natural basis for representation selection.

%
%
However, unlike policy learning through online interaction, world-models are typically trained offline on transitions of an environments state induced by certain actions, including suboptimal ones.
Simulation environments provide viability in generating the large volumes of streaming experiences required, while not being constrained by real playback duration and media retrieval, allowing for practical collection times.
Park \cite{mao_park_2019} adapted the introduced Pensieve environment into a more standardised interface for \acrshort{rl}-oriented interaction, more closely aligned with common workflows.
However, this environment remains primarily centred around policy training, rather than dataset generation for representation selection.
Beyond \acrshort{rl}-specific environments, other simulators have focused on reproducible \acrshort{abr} evaluation and player-oriented analysis. These systems provide stronger support for \acrshort{abr} comparison under controlled conditions, but have limitations in exporting full state-representation transitions.
%
Sabre \cite{spiteri_theory_2019} provides high utility for trace-driven \acrshort{abr} simulation, supporting temporal playback analysis across adaptation algorithms, video descriptions, and network traces. The simulation model primarily focuses on \acrshort{qoe}-centric outputs such as selected bitrate, bitrate oscillation, download time, downloaded segment size, rebuffering behaviour, and segment abandonment events.
However, Sabre is structured around individual simulation session generation and does not natively support aligned simulator state, representation decision, and outcome metrics for each \acrshort{abr} decision. Each invocation is configured around singular input dimensions in content, network trace, and adaptation configuration, meaning multidimensional space exploration requires external orchestration. 
%
AdViSE \cite{zabrovskiy_advise_2017} and the cloud-compatible CAdViSE \cite{taraghi_cadvise_2020} provide frameworks for rapid automated testing of adaptive media players and \acrshort{abr} algorithms under controlled experimental conditions. AdViSE supports evaluation of \acrshort{has} players, primarily players in real-world services, while CAdViSE extends functionality through cloud-based deployment for improved scalability. These are well suited to end-to-end player evaluation, where player behaviour, delivery format, and network shaping fulfil an experimental target.
%
While these approaches provide useful functionality, their session-level outputs limit their use for post-hoc analysis of the temporal consequences in \acrshort{abr} decisions, as required for offline world-model training.

\section{Apollo} \label{sec:apollo}

We introduce Apollo, a concurrent simulation framework for \acrshort{abr} streaming that aims to reflect the conditions of a practical player in a streamlined, headless manner.
Rather than executing a browser-based player, Apollo simulates representation selection, segment downloading, buffer evolution, and playback outcomes over structured content manifests and network traces.
For accuracy, our simulator was informed by the behaviour of practical \acrshort{dash} players such as \textit{dash.js} \cite{dash_industry_forum_dash-industry-forumdashjs_2026}, while drawing influences from Park \cite{mao_park_2019}, and Sabre \cite{spiteri_theory_2019}, particularly in relation to network trace replay and segment download modelling.
The central concept in Apollo is the \textit{Transition}, representing a single adaptation decision within the simulated playback sequence. At decision step $t$, a transition records the simulation state observed by the adaptation policy, $S_t$, the selected representation, $R_t$, and additional resulting information, $I_t$. A transition can be expressed as
\begin{equation} 
    \tau_t = (S_t, R_t, I_t),
\end{equation}
where $I_t$ may contain outcomes such as download duration, buffer evolution, rebuffering, or metrics supplied by modular providers.
These are temporally collected for a video of $N$ segments, creating $T = [\tau_0, \tau_1, \dots, \tau_{N-1}]$, allowing for temporal analysis of representation-selection decisions and downstream affects.

\subsection{Input Parameters and Scenario Definition}
Simulations are executed through a permutation-driven scenario generation process. This ingests configurable simulator inputs and generates the Cartesian product across content manifests, network trace files, adaptation policies, and simulation parameters, including segment duration and buffer specifications.
Each generated permutation is assigned a unique identifier and forwarded for execution, allowing for input space reproducibility, filtering, or concurrent worker distribution.

\begin{enumerate}
    \item \textit{Video Catalogue:} the video catalogue provides the content manifests required for simulation. Each entry describes a streamable video, similar to a \acrshort{dash} manifest, containing per-segment information for each representation across the content, definable as matrix $M[N, R]$ were $N$ is total segments in the video, and $R$ is the total bitrate representations of the video. Each representation includes encoded bitrate, segment size, resolution, codec, and a perceptual quality metric averaged across the segment, represented using \acrfull{vmaf} \cite{netflix_toward_2016}.
    Since bitrate and encoded segment size are provided on a per segment basis, Apollo can simulate \acrfull{vbr} content were download requirements can vary temporally.
    \item \textit{Network traces:} A collection of files in the structure of two columns: a timestamp in seconds, and a throughput value in bytes.
    During simulation, each scenario loads the linked trace file estimating segment downloads to update the simulation time and playback state. For traces with temporal gaps, traces are utilized until the next timestamp is passed in simulation.
    \item \textit{Simulator Configuration:} Configuration parameters are options of possible simulation that are independent of the selected content or policy. These include segment duration, maximum buffer size, initial buffer size, and additional configuration values that need to be simulated. These variations are generated, and included in the permutation-generation scheme.
\end{enumerate}

\subsection{Execution Model}
Due to input permutations being independent, they can be executed concurrently without any linked simulation state, defining each as a streaming scenario.
Each worker receives a scenario definition, initialises the corresponding requirements then simulates the streaming session segment by segment. At each decision point, the assigned \acrshort{abr} algorithm observes the current playback state and selects a representation from the ladder.
Subsequently, the simulator estimates a segment download of the selected encoded segment size and the assigned throughput trace. For a segment of size $S$ bytes under a throughput of $Th$, the download duration is given by $D = S / Th$. In Apollo, throughput is represented as a temporal sequence $Th_t$, where each trace sample defines the available throughput at simulation time $t$.
As the download progresses, Apollo advances through samples progressively reducing the remaining payload to current throughput capacity.

\subsection{State-Transition Output Schema}
Apollo records the simulation as a sequence of transitions, with each corresponding to a single representations-selection decision.

Each transition includes the current step, active simulator state, representation information, and recorded outcomes.
The recorded state includes buffer-based metrics, such as maximum buffer size and occupancy, simulation time, and recent throughput observations collected through sliding window history.
Representation-related data is provided, including the previously selected representation, with associated bitrate, resolution, segment size, codec, and perceptual quality information (if provided).
From the selected representation, Apollo provides the resulting transition outcome, including download time, rebuffering time, and updated playback state.

\subsection{Limitations}
Similar to Sabre, Apollo does not simulate low-level transport protocols such as TCP, or their internal dynamics, like congestion-control. This abstracts away the packet-level effects such as retransmission, connection establishment, request failures, and recovery behaviours.
Additionally, Apollo also does not model segment abandonment. Once a representation has been selected and its segment download has begun, the simulator continues that download even is subsequent traces worsen. As a result, the current implementation does not represent player behaviours where in progress segments may be cancelled and reevaluated. This can limit fidelity of algorithms that incorporate abandonment or replacement strategies into its functionality.
Additionally, segment scheduling is simplified to occur when sufficient buffer capacity becomes available for the subsequent segment. This differs from production players which may apply additional conditions or delays based on buffer state, representation level, or policy specified logic.

Finally, the current simulator models video segment downloading only. In traditional \acrshort{dash} deployments, audio is delivered separately, and downloaded on a parallel TCP session. Therefore, Apollo does not account for the additional bandwidth used. This is expected to have limited impact on throughput usage, since audio representations are typically a small fraction of video representations. 

\subsection{Behavioural Fidelity}
To evaluate the behavioural fidelity of Apollo, a pairwise comparison was performed against dash.js \cite{dash_industry_forum_dash-industry-forumdashjs_2026}, using the latter as a reference dash client implementation. The evaluation examines the extent to which Apollo reproduces the representation-selection behaviour of dash.js when exposed to equivalent conditions.
For all evaluation sessions, BOLA \cite{spiteri_bola_2020} was employed as the adaptation policy. Within dash.js, alternative representation-selection rules were disabled to disable, with Apollo using its corresponding BOLA implementation.
For video content, the static \textit{Big Buck Bunny} reference content\footnote{\url{https://dash.akamaized.net/akamai/bbb_30fps/bbb_30fps.mpd}} was utilized.
The videos adaptation set contains ten representations spanning resolutions from $320\times180$ to $3840\times2160$ and bitrate ranges of $200$ to $12000\,\mathrm{Kbps}$ distributed in four-second segments.
Firstly, reference sessions were collected using dash.js under controlled bandwidth conditions using NetLimiter \cite{locktime_software_netlimiter_2026}. A fixed upper bandwidth limit of $20{,}000\,\mathrm{Kbps}$ was applied to minimise transient access to the underlying network capacity. 
Within this upper bound, dynamic bandwidth profiles of 
$\{600, 1000, 1600, 2400,3600, 5200, 7200, 11200, 20000\}$\,kbps
were applied at two minute intervals using a constrained random-walk process, permitting movement up to two adjacent profile levels.
This produced varying sessions containing sustained network conditions, throughput changes and periods of stabilisation.
During each reference session, raw dash.js throughput observations were sampled at one-second intervals. The resulting throughput sequence was subsequently supplied to Apollo.

For comparison, representation-selection decisions produced by Apollo and dash.js were aligned according to their corresponding segment number within each evaluation session. 
Let $i \in \{1, \dots, S\}$ denote the evaluation session and $j \in \{1, \dots, N\}$ denote an aligned media segment within that corresponding session, where $N_i$ represents the total manifest segments. The representation indices selected by Apollo and dash.js are denoted as $a_{ij}$ and $d_{ij}$, respectively, with the evaluated representation ladder containing $K=10$ representations indexed from $0$ to $K-1$.

The absolute representation deviation for each aligned pair is defined as:

\begin{equation} \label{eq:representation_difference}
    \Delta_{ij} = \left| a_{ij} - d_{ij} \right|
\end{equation}

Subsequently, the \acrfull{mae} of representation selection for session $i$ across $N$ aligned segments is defined as:

\begin{equation} \label{eq:representation_mae}
    \mathrm{MAE}_{i} = \frac{1}{N_i} \sum_{j=1}^{N_i} \Delta_{ij}
\end{equation}

To express the deviation relative to the complete representation ladder, \acrshort{mae} is additionally normalised as N\acrshort{mae}:

\begin{equation}
    \mathrm{NMAE}_{i} = \frac{\mathrm{MAE}_{i}}{K-1} \times 100
\end{equation}
Metrics were subsequently aggregated across the $S$ evaluation sessions.
\begin{table}[t]
    \centering
    \large
    \caption{Representation index selection error across evaluation sessions}
    \label{tab:representation_error}
    \resizebox{\columnwidth}{!}{
        \begin{tabular}{c|cccc}
            \toprule
            Session ($i$) & MAE & NMAE (\%) & Osc. Error & Norm. Osc. Error (\%)\\
            \midrule
            0 & 0.157 & 1.74 & \textbf{0.013} & \textbf{0.14} \\
            1 & 0.585 & 6.50 & 0.025 & 0.28 \\
            2 & \textbf{0.145} & \textbf{1.61} & 0.019 & 0.21 \\
            3 & 0.176 & 1.96 & \textbf{0.013} & \textbf{0.14} \\
            4 & 0.245 & 2.72 & 0.032 & 0.35 \\
            5 & 0.308 & 3.42 & 0.038 & 0.42 \\
            6 & 0.491 & 5.45 & 0.070 & 0.77 \\
            7 & 0.428 & 4.75 & 0.051 & 0.56 \\
            8 & 0.176 & 1.96 & 0.019 & 0.21 \\
            9 & 0.522 & 5.80 & 0.032 & 0.35 \\
            \midrule
            Aggregate & 0.323 \textpm\, 0.787 & 3.59 & 0.031 \textpm\, 0.018 & 0.34 \\
            \bottomrule
        \end{tabular}
    }
\end{table}
Table~\ref{tab:representation_error} presents the \acrshort{mae}, and N\acrshort{mae} for each evaluation session, and aggregate terms. 

Across the evaluated sessions, Apollo exhibited a \acrshort{mae} of $0.323$ representations from dash.js, equivalent to $3.59\%$ of the full representation-ladder range.
As observed \acrshort{mae} remains substantially below one representation level, differences between selections were predominately identical or limited to adjacent representations.
Across all aligned segment pairs, $74.84\%$ resulted in identical representation selection between Apollo and dash.js, increasing to $97.48\%$ when differing by at most one representation level were considered. 
Consequently, only $2.52\%$ of aligned decisions differed more than one representation level.

However, representation-selection accuracy does not independently characterise the temporal stability of an adaptation policy. Therefore, the oscillation in representation selection consecutive segments was considered.
For $X$, the mean oscillation within session $i$ is defined as:

\begin{equation}
    \Omega_i^X = \frac{1}{N_i-1} \sum_{j=2}^{N_i} \left|X_{ij}-X_{i(j-1)}\right|
\end{equation}

with the corresponding oscillation error defined as:

\begin{equation}
    E_i^{osc} = \left|\Omega_i^a-\Omega_i^d\right|
\end{equation}

Collectively, the representation-selection and oscillation metrics indicate that Apollo approximately reproduces the adaption dynamics exhibited by dash.js. Across the evaluated sessions, representation selection remained low relative to the available ladder range, while the observed oscillation error indicate similarity in magnitudes of adaptation. Some variation is present between individual sessions, however these deviations did not result in substantial divergence from the reference session.

\begin{figure}
    \centering
    \includegraphics[width=\linewidth]{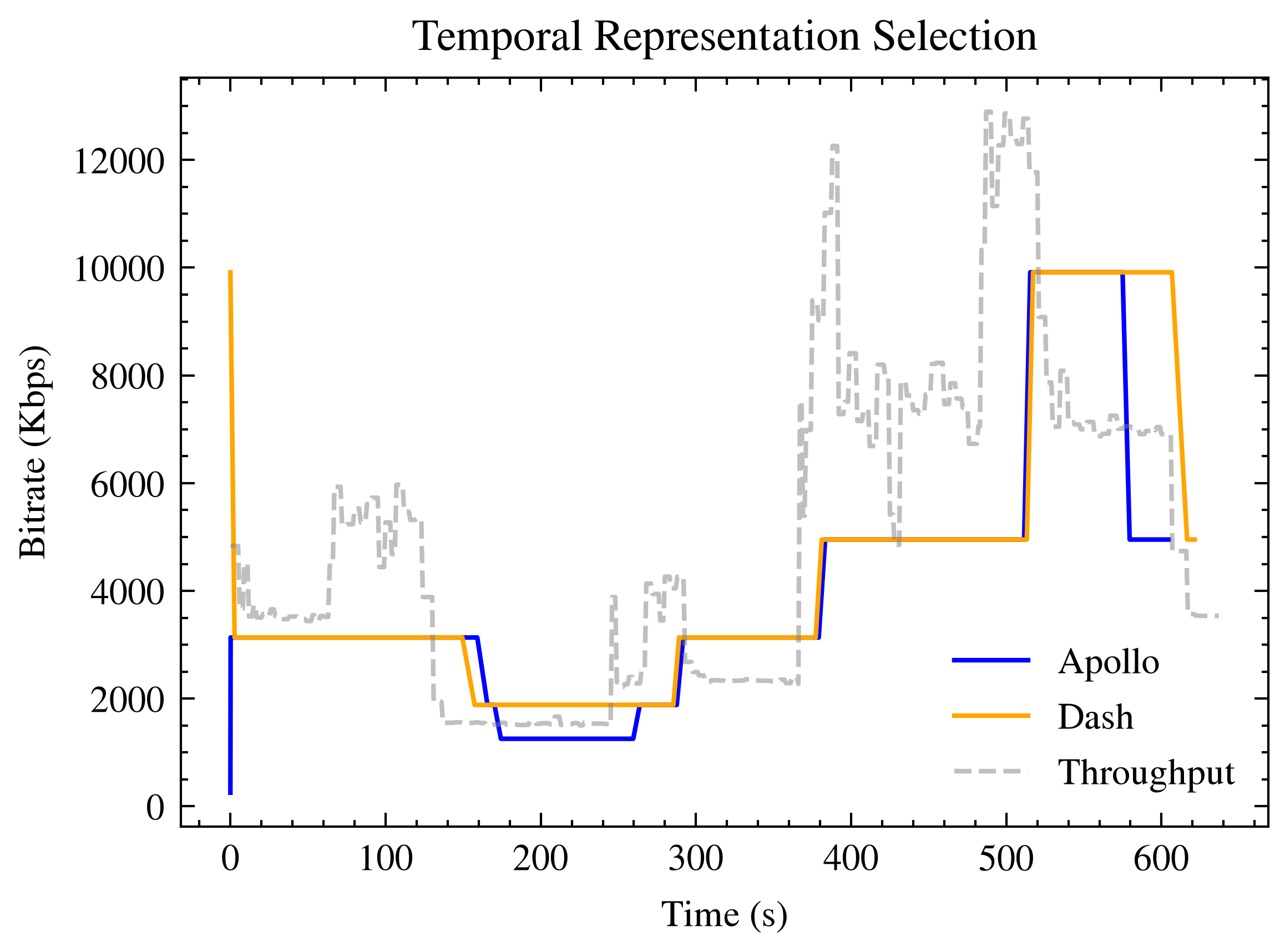}
    \caption{Temporal Representation-Selection across the content, for the sampled throughput of Session 5.}
    \label{fig:session_temporal_representations}
\end{figure}

Additionally, the temporal adaption trajectories of Apollo and dash.js were examined alongside their corresponding throughput trace. Figure~\ref{fig:session_temporal_representations} presents the temporal representation changes of session 5.
Temporal evaluation indicated that the largest representation-selection deviations occurred predominately during the initial playback period, with subsequent decisions converging to either identical or adjacent levels.
Excluding an initial 12 second period playback had little effect on exact representation agreement, but increased within-one representation agreement from $97.48\%$ to $98.98\%$. This suggests that initial playback periods contribute disproportionately to larger representation-deviations.
During start-up, dash.js establishes with an initial bitrate selection procedure while obtaining throughput state, whereas Apollo has no start-up state and purely bound to \acrshort{abr} algorithm selection.

The remaining deviations reflect the intended abstraction of Apollo rather than errors in its adaptation logic. As segments are requested once sufficient buffer capacity is available, without deferred scheduling or segment abandonment, Apollo can maintain a different buffer occupancy to dash.js; since buffer level directly drives BOLA's selection, this can shift decisions even under identical throughput. These simplifications reduce fidelity relative to a browser-based player, but lower per-session overhead, enabling large-scale concurrent exploration of content, trace, policy, and configuration permutations. The resulting fidelity is therefore appropriate for a trajectory-oriented simulator, rather than a replacement for end-to-end player validation.

In the remainder of this paper, Apollo serves two roles: generating the offline trajectories used to train the world model (Section~\ref{sec:methodology_dataset}), and providing the environment in which ABR-JEPA and the baseline algorithms are evaluated (Section~\ref{sec:eval_mpc}). Per-transition energy estimates are appended through the transition provider mechanism, without modification to the core simulator.

\section{ABR-JEPA} \label{sec:abrjepa_methodology}

This section describes the methodology used to construct and train a \acrshort{jepa}-based \acrshort{abr} algorithm for predictive representation selection, through a \acrshort{mpc} decision process.

In contrast to conventional \acrshort{rl}-based approaches, which typically learn a direct policy through reward-driven interaction with the streaming environment, the proposed approach learns a compact representation of temporal trajectories between previous and current streaming states to future targets. The model is trained to capture how: throughput dynamics, buffer health, representation selection, and quality-related features influence future streaming states. These learned dynamics are utilized in the algorithm to evaluate representations through minimising the cost between the current temporal trajectory to the predicted future trajectory.

The methodology is organised around three stages. 
First, the dataset construction process defines how streaming trajectories are simulated, processed, and converted into temporal windows for offline representation learning. 
Second, the \acrshort{jepa}-based model is introduced, including the latent encoder and action-conditioned predictor. 
Lastly, the \acrshort{mpc}-based \acrshort{abr} algorithm for latent-based representation selection.

\subsection{Dataset} \label{sec:methodology_dataset}
A diverse set of offline trajectory data consisting of streaming states, representation-selection, and resulting outcomes including \acrshort{qoe} and energy costs, was generated using Apollo (Section~\ref{sec:apollo}).

The following inputs were provided:
\begin{enumerate}
    \item The content manifests used by the simulator were extracted from SEED \cite{afzal_seed_2025}, which provides per-segment metrics for a range of content encoded in H.264 and H.265, with a fixed segment duration of 5 seconds.
    Each segment includes estimated energy usage for client-side playback (display and decoding) and server-side provisioning (encoding and storage), with retrieval energy being generated within the simulator from trace throughputs.
    To support \acrshort{jepa} window generation, content was filtered to retain sequences of at least 6 segments, spanning the four-step context and two-step prediction horizon.
    A per-segment \textit{quality} metric was then derived as the average \acrfull{vmaf} \cite{netflix_toward_2016} score across each segment.
    
    \item Network traces were drawn from the collection used in MERINA~\cite{kan_improving_2022}, which comprises standard \acrshort{abr} benchmark traces also used in Pensieve \cite{mao_neural_2017} and GreenABR \cite{turkkan_greenabr_2022}. These were supplemented with 4G and 5G traces from the UCC datasets~\cite{raca_beyond_2018, raca_beyond_2020}, providing heterogenous coverage across varying network conditions.
    
    \item \acrshort{abr} algorithms were selected to ensure a varying set of representation-selection behaviours. These included \acrfull{sota} and quality-aware approaches, such as WISH \cite{nguyen_wish_2021} and a \acrshort{vmaf}-utility adjusted BOLA \cite{spiteri_bola_2020}, alongside standard buffer-based and throughput-based rules.
    For improved coverage in less common or suboptimal selection, random and random-walk selection polices were included as edge-case generators.
\end{enumerate}

Dataset train and hold-out splits were constructed at the scenario generation level. The validation split was created using content manifests and network traces not present within the training set to provide evaluation over unseen conditions. Of the eleven retained source videos three were reserved for validation, being \textit{`El Dorado'}, \textit{`Indoor Soccer'}, and \textit{`Lifting off'}\footnote{https://www.cablelabs.com/4k}, alongside a randomly sampled subset of network traces from all sources. Adaptation policies and simulator configurations remained consistent.

The generated scenario data were collated into temporal windows spanning \textit{6} consecutive representation-selection steps. A temporal stride of \textit{3} steps was used between successive windows to reduce temporal overlap and minimise sample similarity.
Context and action input features were normalised prior to training: continuous features were standardised, and categorical features were one-hot encoded. The scaling statistics were computed on the training split only, then applied to the validation split.

Separately, each component of the transition cost was mapped to the bounded range of $[0, 1]$, so that the assigned weights, rather than feature magnitudes, determine the relative importance of each component. This allows for a \acrshort{qoe} and energy-aware costing, defined as $c_t$ for the transition from state $S_t$ to $S_{t+1}$:
\begin{align}
    C^{q}_t &= \left( 1 - q_t \right)^\alpha \\[2pt]
    C^{b}_t &= \max\!\left(0, \frac{\beta - b_{t+1}}{\beta}\right) \\[2pt]
    C^{e}_t &= \min\!\left(1, \frac{e_t}{e_{95}}\right)
\end{align}
which are combined as
\begin{equation}
c_t =
\begin{cases}
    (1+\varepsilon)\,(w_q + w_b + w_e), & r_t > 0, \\[2pt]
    w_q\,C^{q}_t + w_b\,C^{b}_t + w_e\,C^{e}_t, & \text{otherwise},
\end{cases}
\label{eq:transition_cost}
\end{equation}

where $q_t \in [0, 1]$ is the normalised \acrshort{vmaf} score of the selected representation, and $\alpha = 1.5$ shapes $C^{q}_t$ as a convex function of $q_t$. 
The term $b_{t+1}$ is the post-transition buffer level normalised by the maximum buffer size; $C^{b}_t$ penalises selections that deplete the buffer below a minimum target of $\beta = 0.2$ (20\% of capacity) otherwise zero.
The term $e_t$ is the energy consumed by the transition, normalised by the 95th percentile $e_{95}$ of the training set, and clipped at 1.
Rebuffering is treated as a discrete event, making any transition incurring a stall ($r_t > 0$) be assigned to the maximum attainable weighted cost, $w_q + w_b + w_e$, increased by a margin of $\varepsilon = 0.3$. This ensures a stall is always more costly than any non-stalling alternative.
The weights were set to $\omega_q = 1.0$, $\omega_b = 0.85$, and $\omega_e = 1.0$.

\subsection{World Model} \label{sec:methodology_worldmodel}

The proposed world model is trained using a value-guided \acrshort{jepa} formulation derived from \cite{destrade_value-guided_2026} and adapted to \acrshort{abr} streaming.
The objective is to learn a geometric latent representation in which the distance between streaming states reflects their cost-aware temporal relationship.
However unlike the original formula, which sampled multiple varying goals across the future trajectory, our proposed training uses a fixed temporal relationship between the current state $S_t$, subsequent state $S_{t+1}$, and goal state $S_{t+2}$, providing a two-step goal conditioned horizon.

The \acrshort{jepa} architecture consists of three primary components: a temporal encoder denoted as $E_{\theta}(X)$, an action embedder, denoted $A_{\phi}(r_i)$, and an action-conditioned predictor, denoted $P_{\psi}(z_t, a_{r_i})$, where $\theta, \phi, \psi$ represent the trainable parameters of each component, respectively.
For a streaming state at time $t$, the encoder receives a temporal context of streaming states
\begin{equation}
    X_t = [S_{t-3}, S_{t-2}, S_{t-1}, S_{t}]
\end{equation}
and maps to latent representation $z_t = E_\theta(X_t)$.
The action embedder maps representation-level features, such as bitrate, resolution, segment size, and quality defined as \acrshort{vmaf}, into an action embedding.
The predictor subsequently learns the action-conditioned transition from $z_t$ towards $z_{t+1}$ of the future context $X_{t+1}$ created post representation selection.

To impose the cost-aware structure on the latent representation, the encoder is trained using an \acrfull{iql} objective \cite{kostrikov_offline_2021}. For windows $(X_t, X_{t+1}, X_{t+2})$ with transition costs $(c_t, c_{t+1})$, let $V_\theta(z_i,z_j) = -d( z_i, z_j)$ where $d(\cdot, \cdot)$ denotes the latent-space distance metric used.
For start step $i$ and goal step $g$, we minimise the mean \acrshort{iql} loss via gradient descent:
\begin{equation}
    L_{IQL} = \sum_{i=t}^{t+1}\,\sum_{g=t+1}^{t+2} L_{\tau}^{2} \Big( -c_i + \gamma V_{\bar{\theta}} \left( z_{i+1}, z_g \right) - V_\theta \left( z_i, z_g \right) \Big)
\end{equation}
where $\bar{\cdot}$ denotes a stop gradient, and the term $L_\tau^2(x) = | \tau - 1_{x<0} | x^2$ performs expectile loss.
The selection of $\gamma$ and $\tau$ is detailed in Section~\ref{sec:model_hyperparameters}.
Following the reference formulation, we also explore using quasimetric distance over Euclidean distance in definition overriding $d$, using Interval Quasimetric Embedding \cite{wang_improved_2024}, to allow for non-symmetrical geometry.

Furthermore we include a regularisation ablation based on \acrfull{sigreg} \cite{balestriero_lejepa_2025}, adopting its sub\-space-based variant Sub-\acrshort{sigreg} \cite{zhao_sub-jepa_2026}.
This variant was preferred over standard \acrshort{sigreg}, which regularises the structure of the complete latent representation towards an isotropic Gaussian distribution. Applied globally,  this constraint may restrict local structure within the latent space, whereas Sub-\acrshort{sigreg} applies the same objective independently across partitions of the latent representation, better preserving localised latent structure.
When regularisation is enabled, the encoder loss is extended to:
\begin{equation}
    L_{IQL} + \lambda_{sig}\operatorname{Sub-SIGReg}(z_t, z_{t+1}, z_{t+2})
\end{equation}
with a parameter of $\lambda_{sig} = 0.1$ controlling the regularisation objective, taken from LeWorldModel \cite{maes_leworldmodel_2026}.

\begin{table}
\centering
\normalsize
\caption{Variations of trained ABR-JEPA models and identifiers}
\label{tab:model_permutations}
\begin{tabular}{c|cc}
    \toprule
    Model      & Distance    & Regularisation \\
    \midrule
    eucli      & Euclidean   & --             \\
    eucli\_sig & Euclidean   & Sub-SIGReg     \\
    quasi      & Quasimetric & --             \\
    quasi\_sig & Quasimetric & Sub-SIGReg     \\
    \bottomrule
\end{tabular}%
\end{table}

Following encoder training, parameters $\theta$ are frozen and the predictor is trained. For each representation action $r_i$ an action embedding is created, defined as $a_{i} = A_{\phi}(r_i)$, to predict a action-conditioned future latent estimate, denoted as $\hat{z}_{t+1} = P_{\psi}(z_t, a_{i})$.
The predictor and action embedder are jointly optimised using \acrfull{mse} between the encoded latent representation $z_{t+1}$ and its predicted representation $\hat{z}_{t+1}$:

\begin{equation}
    L_{pred} = \operatorname{MSE}
    \left( 
        z_{t+1},
        \hat{z}_{t+1}
    \right)
\end{equation}

\subsubsection{Hyperparameters} \label{sec:model_hyperparameters}

\acrshort{iql} parameters were initially set following the  quasimetric values used by Destrade et al.~\cite{destrade_value-guided_2026}, with $\gamma = 0.93$ and $\tau = 0.60$. 
Models trained stably with this initial $\gamma$, which was therefore held fixed throughout.
The expectile $\tau$ proved particularly significant for this formulation, as it determines whether the learned costs are optimistic ($\tau > 0.5$) or pessimistic ($\tau < 0.5$). Within the expectile loss, values of $\tau > 0.5$ bias estimates upwards as the \acrshort{iql} formulation uses a negative distance, which compresses latent distances and underestimates transition costs. 

All settings of $\tau$ trained stably, with differences emerging only during \acrshort{mpc} evaluation.
The initial value of $\tau = 0.6$ trained stably but proved overly optimistic in selection, greedily choosing high-quality representations with large download costs inducing stalls. A further optimistic setting of $\tau = 0.8$ behaved similarly.
A neutral setting of  $\tau = 0.5$ outperformed both, producing more stable selections to avoid rebuffering, but still favoured quality, implicitly assuming favourable throughput conditions within the latent space.
The pessimistic $\tau = 0.3$ improved it further clearly separating stall states.
This is consistent with the stochastic nature of network throughput in \acrshort{abr} streaming: optimistic estimates assumes favourable throughput conditions, whereas pessimistic estimates account for adverse outcomes.

\subsection{ABR-JEPA} \label{sec:methodology_abrjepa}
The trained world model is integrated into an \acrshort{abr} algorithm through \acrfull{mpc}, with candidate actions evaluated by their predicted latent cost over a two-step horizon.
At each representation-selection step, recent streaming conditions are collated into a fixed-length temporal context $X_t$ and encoded into its latent representation $z_t$.
The available representations for the current and subsequent segments are denoted $\mathcal{R}_t$ and $\mathcal{R}_{t+1}$, with each representation $r_i$ embedded as $a_i = A_{\phi}(r_i)$.

The predicted cost of an action $a$ from latent state $z$ is the latent distance to its predicted successor state:
\begin{equation}
    \hat{c}(z, a) = d\left( z, P_{\psi}\left( z, a \right) \right),
\end{equation}
Immediate candidate costs are screened, retaining those where $\hat{c}(z_t, a_i) < \kappa$, where $\kappa$ is the margined stall cost in Equation \ref{eq:transition_cost} with a $0.9$ scalar.
Each candidate $r_i \in \mathcal{R}_t$ is then scored by its immediate cost plus the discounted cost of the subsequent decision:
\begin{equation}
    J(r_i) = \hat{c}\left( z_t, a_i \right) + \gamma\, \bar{c}^{\,(i)}_{t+1},
\end{equation}
where $\bar{c}^{\,i}_{t+1}$ is the mean of $\hat{c}\big(\hat{z}^{\,i}_{t+1}, a_j\big)$ over all $r_j \in \mathcal{R}_{i+1}$, evaluated from the predicted latent $\hat{z}^{\,i}_{t+1} = P_{\psi}(z_t, a_i)$, and $\gamma$ is the discount factor used during training.

The target representation is then selected as:
\begin{equation} \label{eq:mpc_reprentation_argmin}
    r_t^* = \underset{r_i \in h(\mathcal{R}_t)}{\operatorname{argmin}} \; J(r_i),
\end{equation}
where $h(\cdot)$ applies a conservative limit on choices when the buffer falls below the low-buffer level $\beta$ based upon the harmonic mean $\hat{T}_t$ of the last $N_T$ throughput samples, retaining representations of an estimated download time within a margin $\mu$ of segment duration $D$:
\begin{equation}
    h(\mathcal{R}_t) = \left\{ r_i \in \mathcal{R}_t \;:\; \left( b_t \geq \beta \;\vee\; \frac{s_i}{\hat{T}_t} \leq \mu D \right) \right\} \cup \left\{ r_{\min} \right\},
\end{equation}
where $s_i$ is the segment size of $r_i$ and $r_{min}$ is the representation with the smallest segment size, which is always retained.

Following selection, $r_t^*$ is refined by a perceptual downshift that exploits the \acrfull{jnd} in \acrshort{vmaf}, taken as 6 points \cite{ozer_7_2017}. Among feasible representations of equal or lower quality, the segment of smallest size whose \acrshort{vmaf} lies within one \acrshort{jnd} of $r_t^*$, with the additional constraint of not introducing a perceptible quality switch relative to the previous segment.

\section{Evaluation} \label{sec:evaluation}

\begin{table*}[t]
\centering
\caption{Model fit on validation split. Encoder metrics compare geometric distance to transition cost; predictor metrics compare predicted against encoded latent cost. Best values in bold.}
\label{tab:model_fit_metrics}
\begin{tabular*}{\textwidth}{@{\extracolsep{\fill}}l cccc cccccc}
\toprule
 & \multicolumn{4}{c}{Encoder} & \multicolumn{6}{c}{Predictor} \\
\cmidrule(lr){2-5} \cmidrule(lr){6-11}
Configuration & MAE $\downarrow$ & MSE $\downarrow$ & $R^2$ $\uparrow$ & Spearman $\uparrow$ & MAE $\downarrow$ & MSE $\downarrow$ & Cosine Sim. $\uparrow$ & Dist. $R^2$ $\uparrow$ & \makecell{Dist.\\Spearman} $\uparrow$ & Rel. Error $\downarrow$ \\
\midrule
Eucli & 0.51 & 0.56 & 0.58 & 0.77 & \textbf{0.11} & \textbf{0.03} & 0.84  & 0.54 & 0.80 & 0.51 \\
Eucli\_sig & 0.57 & 0.63 & 0.53 & 0.72 & \textbf{0.11} & \textbf{0.03} & \textbf{0.97}  & 0.43  & 0.81  & 0.23 \\
Quasi & \textbf{0.19} & \textbf{0.10} & \textbf{0.92} & \textbf{0.89} & 0.15 & 0.06 & \textbf{0.97} & 0.78  & \textbf{0.85} & \textbf{0.20}  \\
Quasi\_sig & 0.25 & 0.15 & 0.89 & 0.85 & 0.18 & 0.07 & 0.96 & \textbf{0.79}  & 0.83 & 0.28 \\
\bottomrule
\end{tabular*}
\end{table*}

We evaluate all world-model variants listed in Table~\ref{tab:model_permutations} at two levels. 
First, at the model level, we assess how well each encoder and predictor capture the imposed transition costs, comparing distance metrics and regularisation configurations. 
Second, at the application level, each trained model is integrated into the proposed \acrshort{mpc} controller and evaluated within the Apollo simulator, against both energy-aware \acrshort{sota} and conventional \acrshort{abr} approaches. Both levels use the held-out validation split, such that all content and network traces are unseen conditions.

\subsection{Model Evaluation} \label{sec:eval_model_fit}

For model-level evaluation, the controller is assessed against the two groups of algorithms for both encoding and prediction across three aspects: cost accuracy (MAE, MSE), explained variance ($R^2$) and ranking fidelity (Spearman). Prediction is additionally assessed through latent reconstruction, using cosine similarity and relative L2 error per distancing space.

Table~\ref{tab:model_fit_metrics} reports the regression fit of the latent encoder and predictor against ground-truth transition costs.
Across both distances, quasimetric yields a closer fit than its Euclidean counterpart, with lower error (\acrshort{mae} 0.19 vs. 0.51) indicated the learned geometry more accurately reflects imposed transition costs.
Additionally, quasimetric understands a greater proportion of cost variance ($R^2$ 0.92) and rank ordering (Spearman 0.89). The latter is particularly relevant towards planning, as the \acrshort{mpc} selection process of Equation \ref{eq:mpc_reprentation_argmin} depends upon the relative encoded costs.
In contrast, the Euclidean alternative struggles to represent the variance of single-step costs ($R^2$ 0.58), although in two-step latent costs $z_t \rightarrow z_{t+2}$ variance ($R^2$ 0.70) and rank ordering (Spearman 0.83) improve.
This suggests that symmetric distance can capture accumulated cost of multiple transitions but lacks enough resolution to distinguish individual ones, which is what the planner compares at each selection process.
A plausible cause is the asymmetric nature of \acrshort{abr} transitions, where the cost of moving from a low to a high state is not equivalent to that of the reverse, which a symmetric distance such as Euclidean cannot accurately represent.
Sub-\acrshort{sigreg} produced a slight reduction in encoder fit across both distance formulations. This behaviour is consistent with the role of the regularizer of constraining each latent partition towards an isotropic Gaussian, which competes in geometric shaping.

The predictors reproduce latent transitions accurately, with high cosine similarity of 0.96--0.97 and relative error of 0.20-0.28 across all configurations except unregularised Euclidean  (0.84 and 0.51, respectively). 
As each configuration learns a latent space of differing scale, distance-based and normalised metrics provide a more comparable measure than absolute latent error.
For euclidean-based models, low latent error does not translate into cost fidelity, explaining on 43-54\% of cost variance.
The quasimetric configurations maintain costs more faithfully ($R^2$ 0.78-0.79), although below the corresponding encoder fit ($R^2$ 0.92), indicating some loss of magnitude through prediction.
While prediction was only partially preserved, the Spearman correlation of 0.80-0.85 shows intended cost ordering is maintained, which is key for the argmin-based \acrshort{mpc} selection.
The predictor therefore preserves which candidates are cheaper over their overall magnitude, which may affect the applied $\kappa$ threshold.

\subsection{MPC Evaluation} \label{sec:eval_mpc}

\begin{table*}[t]
\centering
\small
\caption{\acrshort{qoe} comparison across all content--trace pairs (mean $\pm$ 95\% CI).}
\label{tab:qoe_comparison}
\begin{tabular}{l ccccc}
\toprule
Algorithm & \acrshort{qoe} $\uparrow$ & \acrshort{vmaf} $\uparrow$ & Rebuffer (s) $\downarrow$ & \acrshort{jnd}-Switches $\downarrow$ & Power (W) $\downarrow$ \\
\midrule
Rate-based & $16.14 \pm 0.19$ & $28.56 \pm 0.19$ & $\bm{3.27 \pm 0.08}$ & $1.68 \pm 0.01$ & $494.82 \pm 1.33$ \\
BOLA & $20.68 \pm 0.26$ & $37.10 \pm 0.30$ & $17.48 \pm 0.63$ & $\bm{0.92 \pm 0.00}$ & $507.14 \pm 1.41$ \\
RobustMPC & $21.29 \pm 0.20$ & $36.92 \pm 0.20$ & $3.77 \pm 0.10$ & $2.06 \pm 0.01$ & $517.59 \pm 1.34$  \\
WISH & $24.70 \pm 0.26$ & $41.25 \pm 0.22$ & $6.48 \pm 0.17$ & $1.68 \pm 0.01$ & $503.88 \pm 1.17$ \\
E-WISH & $24.34 \pm 0.24$ & $39.40 \pm 0.20$ & $5.64 \pm 0.15$ & $1.60 \pm 0.01$ & $485.52 \pm 0.29$ \\
\midrule
Eucli & $20.08 \pm 0.20$ & $36.92 \pm 0.16$ & $5.83 \pm 0.15$ & $2.23 \pm 0.01$ & $\bm{481.85 \pm 0.26}$ \\
Eucli\_sig & $23.47 \pm 0.24$ & $40.02 \pm 0.20$ & $7.40 \pm 0.18$ & $1.74 \pm 0.01$ & $488.01 \pm 0.32$ \\
Quasi & $26.46 \pm 0.27$ & $\bm{49.50 \pm 0.18}$ & $11.00 \pm 0.24$ & $2.60 \pm 0.01$ & $498.38 \pm 0.32$ \\
Quasi\_sig & $\bm{28.17 \pm 0.27}$ & $48.37 \pm 0.17$ & $6.39 \pm 0.13$ & $2.30 \pm 0.01$ & $497.25 \pm 0.32$ \\
\bottomrule
\end{tabular}
\end{table*}

For \acrshort{mpc}-level evaluation, the controller is compared against four \acrshort{qoe}-focused algorithms: a rate-based algorithm adapted from the dash.js player \cite{dash_industry_forum_dash-industry-forumdashjs_2026}, BOLA \cite{spiteri_bola_2020}, RobustMPC \cite{yin_control-theoretic_2015}, and WISH \cite{nguyen_wish_2021}, representing throughput-based, buffer-based, control-based, and hybrid weighted-sum adaptation, respectively.
The is additionally compared against the energy-aware E-WISH \cite{lorenzi_e-wish_2024}. GreenABR \cite{turkkan_greenabr_2022} was not included as its learned policy requires a fixed bitrate ladder, while its ladder-agnostic alternative GreenABR+ \cite{turkkan_greenabr_2024} has no publicly available implementation.
All policies simulate streaming of the validation videos and content descriptors, outlined in Section \ref{sec:methodology_dataset}, and are evaluated on end-to-end energy and \acrshort{qoe}.
\acrshort{qoe} is scored with the \acrshort{vmaf}-based model of de Fez et al. \cite{de_fez_new_2020} (Eqs. 7-8) using their parameters $\lambda = 1$, $\gamma = 900$ and $\delta = 0$, with $\gamma \in {300, 1500}$ used as sensitivity analysis, following their evaluation.
Throughput traces were filtered to exclude those whose not representative of relatively sustained conditions. These were predominantly traces with high throughput during active periods but suddenly fractional drops producing unstable session outcomes, which is uninformative for paired comparison.
Each trace was resampled at the segment duration $D$, giving throughput samples $T_1, \dots, T_M$, and its burstiness was quantified by the mean absolute change between consecutive samples, relative to the median throughput,
\begin{equation}
    O = \frac{1}{\operatorname{median}(T)} \cdot \frac{1}{M-1} \sum_{m=1}^{M-1} \lvert T_{m+1} - T_m \rvert .
\end{equation}
As $O$ is positively skewed across traces, outliers were identified on a logarithmic scale using Tukey's upper fence, $Q_3 + 1.5\,\mathrm{IQR}$ of $\log_{10} O$. Excluding traces exceeding the fence ($15.323 < O$), removing 21 of 643 traces.

The results are presented in two parts, with all polices streaming identical content-trace pairings so that each reflects differences in selection alone.
First, \acrshort{qoe} is compared against all algorithms. Second, energy usage is examined relative to E-WISH, assessing the efficiency of the \acrshort{qoe}-energy trade-off against ABR-JEPA variants.

\subsubsection{QoE}

\begin{figure*}[!ht]
    \centering
    \includegraphics[width=\textwidth, height=17em, keepaspectratio]{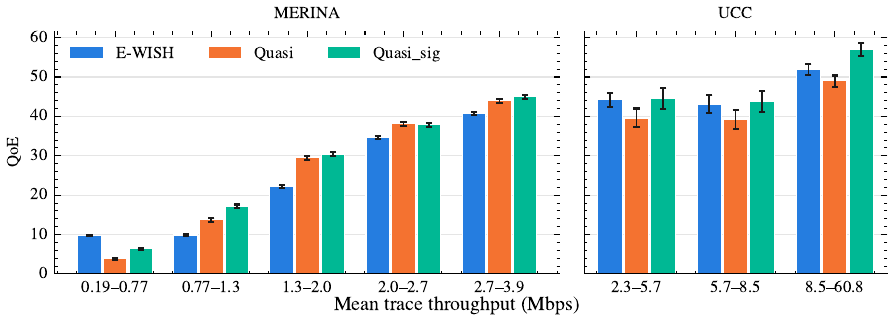}
    \caption{\acrshort{qoe} across evaluation throughput conditions for E-WISH and the quasimetric ABR-JEPA variants. Left: MERINA traces (598). Right: UCC traces (24). Within each source, traces are ordered by mean throughput an separated into bins of equal number of traces. Error bars denote the 95\% confidence intervals.}
    \label{fig:Eval_QoE_to_Throughput_Samples}
\end{figure*}

Table~\ref{tab:qoe_comparison} reports the mean \acrshort{qoe} achieved by our formulation to \acrshort{sota} algorithms. These metrics being: the \acrshort{vmaf}-based \acrshort{qoe} score, delivered \acrshort{vmaf}, rebuffering time, \acrshort{vmaf} switching expressed in \acrshort{jnd}s, and average end-to-end power. 

Overall, the quasimetric variants outperform all other evaluated \acrshort{abr} algorithms in \acrshort{qoe}, achieving  at 26.46 and 28.17 without and with \acrshort{sigreg}, respectively. 
Compared to \acrshort{qoe}-focused algorithms, this represents increases of 7.13-63.94\% and 14.05-74.54\%, respectively, with WISH at the lower end and the rate-based algorithm at the upper. 
Relative to E-WISH, this corresponds to an increase of 8.71\% and 15.74\% in \acrshort{qoe}, and 25.63\% and 22.78\% in delivered \acrshort{vmaf}.
Notably, the regularised variant achieves the higher \acrshort{qoe} despite lower average \acrshort{vmaf}, owing to its reduced rebuffering and oscillation.
However, the Euclidean variants struggle to distinguish themselves from the existing \acrshort{sota} approaches, achieving comparable \acrshort{qoe} and \acrshort{vmaf} rather then exceeding them.
This is consistent with their encoders fit results, mentioned in Section \ref{sec:eval_model_fit}, recovered only 43--54\% of the variance in transition cost making the cost geometry weaker.

The \acrshort{qoe} is seen within the the alternative weighting of rebuffering within the \acrshort{qoe} model. At both values ($\gamma = 300$ and $1500$) the quasimetric variants retain the highest \acrshort{qoe}, within their margin over the strongest baseline, WISH, remaining within 6.6-7.7\% and 13.1-14.3\% without and with \acrshort{sigreg}, respectively.
The remaining algorithms ordering is likewise unchanged, aside from BOLA and RobustMPC swapping positions at $\gamma = 300$.

In terms of rebuffering, the model variants remain competitive towards WISH and E-WISH. However, the quasimetric model rebuffers the most among them at an average of 11 seconds, alongside the highest delivered \acrshort{vmaf} and \acrshort{jnd}-oscillation, these suggest a greedier pursuit of quality, selecting more readily at the cost of buffer stability and smoothness. \acrshort{sigreg} reduces this tendency at the sacrifice of some \acrshort{vmaf} but yielding the highest overall \acrshort{qoe}.
More broadly, three of the four variants exhibit the largest switching magnitudes of all evaluated algorithms, indicating a current limitation of the current planning formulation.

Figure~\ref{fig:Eval_QoE_to_Throughput_Samples} shows Quasi\_sig generally matches or exceeds E-WISH in \acrshort{qoe}, across the evaluated throughput conditions, while the Quasi variant struggles within the UCC traces being outmatched by E-WISH. The largest \acrshort{qoe} gains being found within the low-to-mid throughput range of the MERINA traces.
However, at the lowest throughputs (0.19--0.77\,Mbps) both quasimetric variants fall below E-WISH in \acrshort{qoe}.
This possibly stems from the models choice of buffer management. In these conditions, the quasimetric variants maintain a mean buffer occupancy of 40--45\% of capacity, and consequently spend twice as many decisions below the set $\beta$ of 20\% (21--23\% against 10\%) limited towards its more conservative planning.

The \acrshort{qoe}-focused algorithms consume comparable or greater end-to-end energy than ABR-JEPA variants, while achieving lower \acrshort{qoe}. This suggests that the proposed formulation remains suitable even where \acrshort{qoe} is the primary objective.

\subsubsection{Energy Usage}

\begin{table}[t]
\centering
\small
\caption{End-to-end energy of Energy-aware approaches. $\Delta$ gives the paired relative difference with 95\% CI.}
\label{tab:energy_comparison}
\begin{tabular}{l ccc}
\toprule
Algorithm & Energy (kJ) $\downarrow$ & $\Delta$ Energy (\%) & \acrshort{qoe}/kW $\uparrow$ \\
\midrule
E-WISH & 102.00 & -- & 49.24 \\
\midrule
Eucli & \textbf{101.19} & \makecell{$\bm{-0.79}$\\$\bm{[-0.84, \,-0.73]}$} & 40.80 \\
Eucli\_sig & $102.60$ & \makecell{$0.59$\\$[0.54,\, 0.63]$} & 46.82 \\
Quasi & $104.69$ & \makecell{$2.64$\\$[2.60, \,2.69]$} & 51.90 \\
Quasi\_sig & $104.47$ & \makecell{$2.38$\\$[2.38,\, 2.49]$} & \textbf{55.24} \\
\bottomrule
\end{tabular}
\end{table}

As the \acrshort{qoe}-focused algorithms were shown to consume comparable or greater energy than the proposed formulation at lower \acrshort{qoe}, the energy evaluation focuses on a pairwise comparison with the energy-aware E-WISH, since both approaches explicitly balance between energy and quality.

Table~\ref{tab:energy_comparison} reports the end-to-end energy of every energy-aware approach, alongside a paired relative different in energy to E-WISH with 95\% confidence intervals and the conversion of \acrshort{qoe} per kW used.
Despite being designed around client-side energy, E-WISH remains highly competitive in end-to-end scenarios, consuming less then other evaluated algorithms except the unregularised Euclidean variant.
Client-side energy differs by less than 1\% across all policies, indicating the difference primarily arises from the non-client components of delivery.
The Euclidean variants achieve the closest energy usage to E-WISH, with the unregularised variant reducing energy by 0.86\% and the regularised version remaining within 0.5\%. However, this coincides with the lower overall \acrshort{qoe} than E-WISH, indicating that their energy usage reflects reduced quality rather a more efficient trade-off.

In contrast, the quasimetric models consume slightly more energy than E-WISH, by 2.38\% and 2.64\% with and without \acrshort{sigreg} respectively, in exchange for higher \acrshort{qoe}.
Rather than purely minimising energy, the planner directs a modest increase in energy towards higher perceptual quality.
This trade-off is reflected within their energy efficiency, achieving an increased \acrshort{qoe} per kW of 5.40\% and 12.19\% relative to E-WISH.
The quasimetric variants therefore occupy a more energy efficient position on the \acrshort{qoe}-energy frontier than E-WISH, rather than a lower energy-used one.

Overall, the evaluation shows that the effectiveness of the proposed formulation depends upon the latent geometry. The quasimetric variants achieve the highest \acrshort{qoe} of all evaluated algorithms while using less energy than every \acrshort{qoe}-focused baseline, and improves the energy efficiency over E-WISH by up to 12.19\%.
The Euclidean variants by comparison remain comparable to existing approaches, reflecting their weaker cost geometry observed in their model fit.

\section{Conclusion} \label{sec:conclusion}
In this work, we presented ABR-JEPA, an energy-aware \acrshort{abr} algorithm that integrates a learned \acrshort{jepa} world model directly into the representation selection process.
By shaping the latent space into a geometric structure where distance reflects the \acrshort{qoe}-energy cost of a transition, representations are selected through \acrshort{mpc} over predicted latent states over a learned policy.

This formulation provides a feasible alternative to \acrshort{rl}-based approaches, with considerable scope for further adaptation.
Our findings indicate, for \acrshort{abr} streaming, quasimetric latent spaces are key to effectively capture transition costs faithfully, and preserving rank ordering for the \acrshort{mpc} planner.
Additionally, the quasimetric variants achieved the highest \acrshort{qoe} of all evaluated algorithms within the given scenarios, beating E-WISH by 8.71\% and the \acrshort{qoe}-focused algorithms by 15.74\%, and 7.13\%-74.54\%.
In terms of energy, they achieved up to 12.19\% higher \acrshort{qoe} per kW than E-WISH, balancing a trade-off of 2.3-2.6\% increased energy usage for higher quality.
By contrast, the Euclidean variants struggled to resolve individual transition costs, despite capturing the accumulated horizon cost. This is consistent with the asymmetric nature of \acrshort{abr} transitions, where a playback states optimal choice varies greatly due to the high impact of stalls.
Nevertheless, they achieved \acrshort{qoe} comparable to the evaluated \acrshort{qoe}-focused algorithms.

While the proposed formulation achieves strong results, several limitations remain in its current design.
The current cost weights, while providing viable results, were iteratively adjusted rather than a full systematic search.
The current cost weights were set through iterative adjustment rather than a systematic search, and the learned trade-off reflects that particular balance.
Optimal values may differ between distance metrics, which a per-geometry search would reveal.
Quality oscillation is current addressed only at selection time through the \acrshort{jnd}-based downshift, rather than within the transition costing.
End-to-end energy attributes encoding and storage to each session, although in \acrfull{vod} these are largely one time costs shared across viewings.
While this provides the end-to-end perspective it may overstate their per-session contribution relative to client-side energy.
Finally, all trajectorires were generated through simulation, driven by real-world throughput traces. Although the simulator was validated against dash.js, real-world deployment would introduce additional variability that are not modelled.

Future work will address these limitations through further ablation of the formulation, including a systematic search of hyperparameters for each distancing type.
For Euclidean, a lower \acrshort{iql} $\gamma$ may reduce the influence of accumulated two-step costs on the learned geometry. 
Integrating selection-time mechanisms, such as conservative feasibility and \acrshort{jnd} downshifting, would allow the world-model to capture these dynamics directly.
Also, the energy formulation could be refined by attributing encoding and storage as a fraction per session, to reflect shared cost across viewings, while also introducing further client-side variation such as display brightness for further variability. However, measured real-world energy data would give more fine grained accuracy and weighting.
A direct comparison against \acrshort{rl}-based energy-aware policies would further position the planning-based formulation.
Lastly, more accurate predictors would support longer planning horizons allowing for greater depth in planning.


\bibliographystyle{IEEEtran}
\bibliography{references}
%
\begin{IEEEbiography}[{\includegraphics[width=1in,height=1.25in,clip,keepaspectratio]{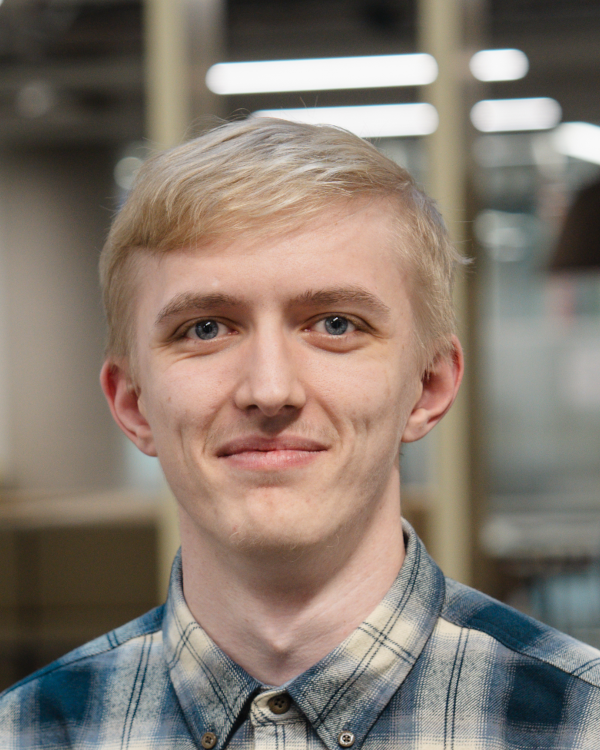}}]{Finn Dudley}
received a B.Sc. in Computer Games Technology in 2022 from Birmingham City University, Birmingham, U.K., where he is currently pursuing a Ph.D. with the School of Architecture, Built Environment, Computing and Engineering. His research interests include adaptive video streaming, machine learning, and energy-efficient multimedia communication.
\end{IEEEbiography}
\vspace{11pt}
\begin{IEEEbiography}[{\includegraphics[width=1in,height=1.25in,clip,keepaspectratio]{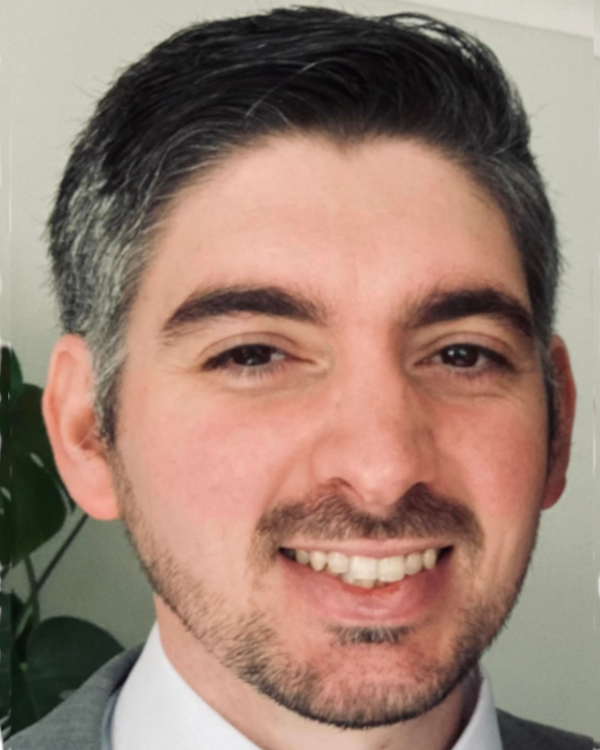}}]{Iain Rice}
 received a BSc Business and Applied Mathematics in 2012 and a PhD in Mathematics in 2015 from Aston University, Birmingham. He is currently Professor of Industrial AI at Birmingham City University with research expertise in Signal Processing, Generative AI and Deep Learning Optimisation. His work has been applied to various domains including Healthcare, Defence, Finance and Marketing.
\end{IEEEbiography}
\vspace{11pt}
\begin{IEEEbiography}[{\includegraphics[width=1in,height=1.25in,clip,keepaspectratio]{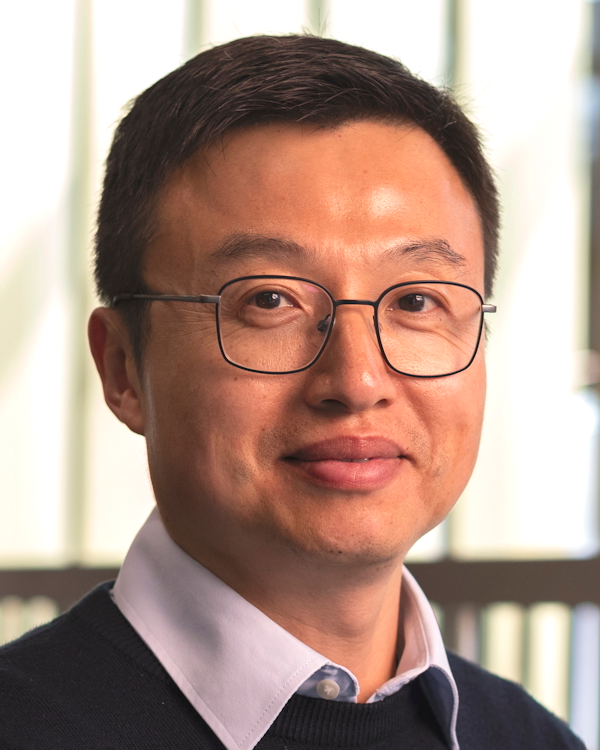} }]{Yonghao Wang}
Dr Yonghao (Leo) Wang is an Associate Professor in Computer Science at Birmingham City University, UK. He received his PhD in Electronic Engineering from Queen Mary University of London. His research interests include image and video processing, digital signal processing, and secure and reliable communications. His work encompasses video steganography and information hiding in H.265/HEVC, low-latency audio processing, and real-time multimedia systems. He also investigates low-latency, time-deterministic and energy-efficient networking for multimedia communications.
\end{IEEEbiography}
\vspace{11pt}
\begin{IEEEbiography}[{\includegraphics[width=1in,height=1.25in,clip,keepaspectratio]{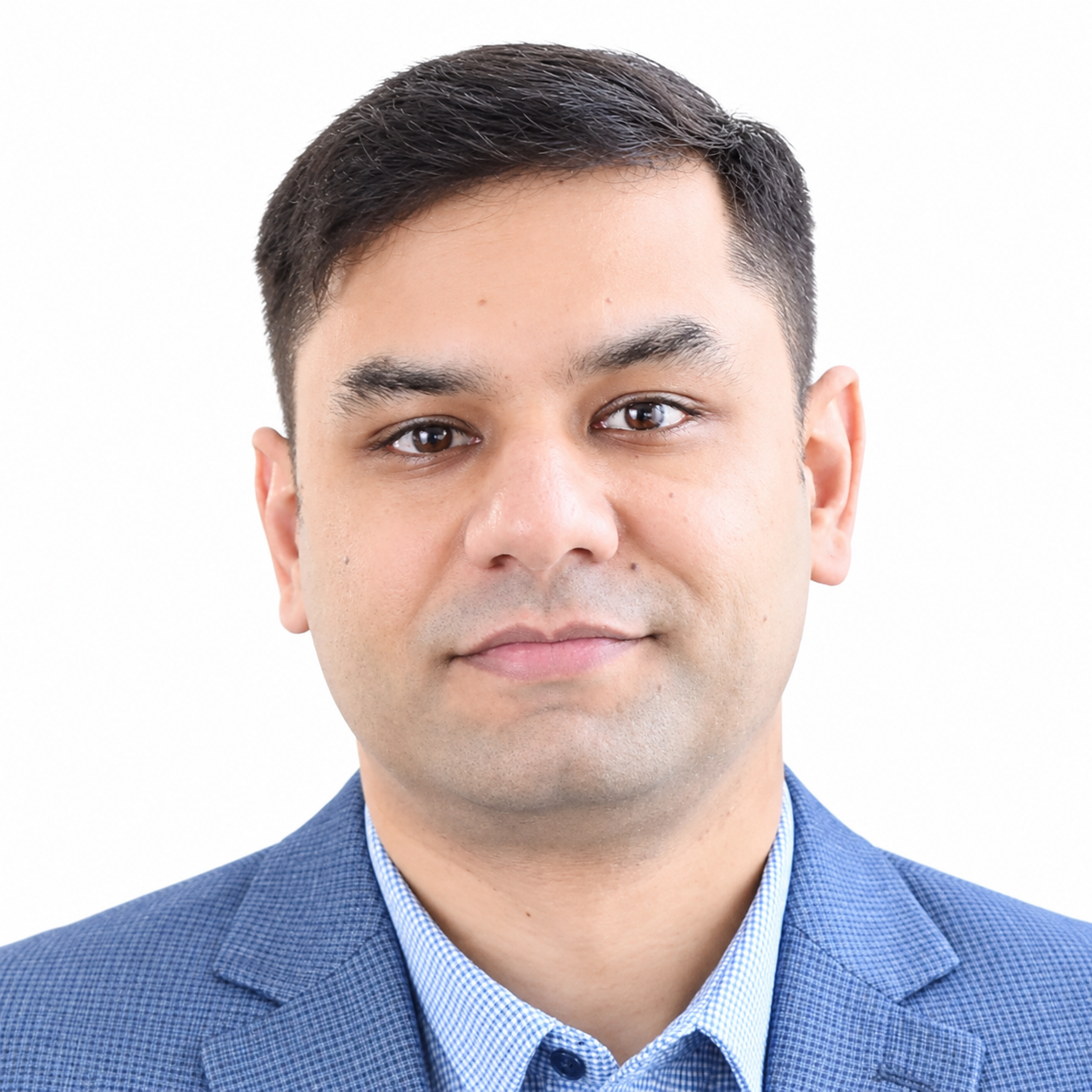}}]{Waqas~ur~Rahman}
received the B.S. degree in Electrical Engineering from the COMSATS Institute of Information Technology, Islamabad, Pakistan, the M.S. degree in Computer Engineering from the University of Engineering and Technology, Taxila, Pakistan, and the Ph.D. degree in Electronics and communications engineering from Kwangwoon University, South Korea, in 2018. He was a Postdoctoral Researcher with Kwangwoon University and Kyung Hee University, South Korea. He is currently a Senior Lecturer in Broadcast Engineering with the Department of Computer Science, Birmingham City University, U.K. He is also a member of the EPSRC Peer Review College and serves as a reviewer for the British Council's Springboard Programme. His research interests include Multi-access Edge Computing, Video Quality Assessment, low-latency video streaming, energy-aware streaming, video analytics, and rate control for video communications over wired and wireless networks.
\end{IEEEbiography}
\vfill

\end{document}